\documentclass{ieeeaccess}
\usepackage{cite}
\usepackage{amsmath,amssymb,amsfonts}
\usepackage{algorithmic}
\usepackage{graphicx}
\usepackage{textcomp}
\usepackage{mathtools}

\DeclarePairedDelimiter\floor{\lfloor}{\rfloor}
\usepackage{subfigure}

\def\BibTeX{{\rm B\kern-.05em{\sc i\kern-.025em b}\kern-.08em
    T\kern-.1667em\lower.7ex\hbox{E}\kern-.125emX}}
\begin{document}
\history{Date of publication xxxx 00, 0000, date of current version xxxx 00, 0000.}
\doi{10.1109/TQE.2020.DOI}

\title{TCAD Modeling of FinFET-based Silicon Hole Qubits}
\author{\uppercase{Saurabh Sant}\authorrefmark{1}, 
\uppercase{Qian Ding\authorrefmark{2}, Andreas Schenk\authorrefmark{1}, and Mathieu Luisier}.\authorrefmark{1}}
\address[1]{Integrated Systems Laboratory, Gloriastrasse 35, Z\"urich, 8092, Switzerland.}
\address[2]{AWS Center for Quantum Computing, 209 S. Holliston Ave, Pasadena, CA 91125, The United States of America.}
\tfootnote{This work was supported by the Swiss National Science Foundation under the NCCR SPIN (grant no 225153).}

\markboth
{Author \headeretal: Preparation of Papers for IEEE Transactions on Quantum Engineering}
{Author \headeretal: Preparation of Papers for IEEE Transactions on Quantum Engineering}

\corresp{Corresponding author: Saurabh Sant (email: sasant@iis.ee.ethz.ch).}

%% Abstract
\begin{abstract}
The Silicon CMOS technology provides a viable pathway for the large scale integration (LSI) of qubits, which is necessary to develop practical quantum computers. Hole spin qubits in gate-controlled quantum dots (QDs) and operating at ultra-low-temperature (1 K) are among the most promising candidates for that. To support the on-going experimental effort, we have developed a suite of TCAD models capable of mimicking the discrete charging and current transport behavior of quantum dots at 1 K within a classical drift-diffusion environment. These models have been implemented in a commercial tool through the C++ physical model interface (PMI) it offers. The effectiveness of our approach is demonstrated with a previously reported two-qubit 5-gate FinFET device. Simulations show that our TCAD models can reproduce the step-like charging behavior of the QDs as well as the current peaks observed at the onset of the charging step. Additionally, we present a post-processing method to calculate the Rabi frequency from the AC E-field response of the device considered. The calculated Rabi frequency turns out to be 60 MHz, in close agreement with the measured range of 30 to 40 MHz, thus validating our approach. In this way, our models enable realistic performance analysis of hole spin qubit device operations, paving the way for multi-qubit large-scale systems.
\end{abstract}

%%Research highlights
%\begin{highlights}
%\item TCAD simulation of Silicon hole spin qubits at 1K,
%\item C++ PMI model for step-like charging of the QDs and associated current onset,
%\item Calculation of Rabi frequency by post-processing the TCAD simulation results.
%\end{highlights}

%% Keywords

\titlepgskip=-15pt

\maketitle

\section{Introduction}\label{intro}

\PARstart{S}{caling} down the dimensions of individual qubits is paramount to realize multi-qubit large-scale quantum computers capable of performing complex computations with quantum error corrections\cite{gonzalez21,acharya23}. Qubit platforms based on the mature silicon CMOS technology  are expected to deliver the desired scaling \cite{Zwanenburg13,loss98,golovach06,kuhlmann18,nat}. As an example, hole spin qubits hosted in double quantum dots (QDs) within a 5-gate silicon FinFET structure have been experimentally demonstrated to operate at temperatures below 4~K \cite{nat,geyer21}. Qubit manipulation in these configurations is typically achieved via electric dipole spin resonance\cite{nat,nowack07,voisin16} (EDSR), driven by microwave (MW) electrical signals applied to the gate electrodes. However, the performance of current hole spin qubit devices remains suboptimal, primarily due to structural imperfections such as individual defects\cite{massai24} and interface roughness\cite{huang17}. To engineer mitigation strategies and optimize device architectures, technology computer-aided design (TCAD) tools offer a powerful approach, provided they can capture the underlying quantum mechanical (QM) effects while maintaining computational efficiency.

In this regard, a TCAD framework combining quasi-stationary and AC analyses at 1~K was recently introduced in Ref.~\cite{ding}. This approach accounts for the electrostatic coupling induced by the gates and enables the determination of the microwave-induced electric field polarization vector. Nevertheless, because this framework relies on the classical drift-diffusion equations (DDEs), it fails to capture the discrete, step-like charging of the QDs, a quantum mechanical phenomenon, resulting instead in a continuous charging behavior that differs from physical reality at ultra-low temperatures. Furthermore, the onset of each discrete charging step is experimentally accompanied by a distinct peak in the hole current, another feature that falls outside the scope of conventional DDEs, but that is characteristic of single-electron transistor (SET) type of devices.

Although a fully quantum-mechanical solver would naturally reproduce both discrete charging and current peaks\cite{bouquet25}, its prohibitive computational cost restricts its applicability to small-scale structures. Consequently, incorporating these effects into a conventional TCAD environment would represent a significant advantage, as it would enable the investigation of larger, more realistic qubit systems within reasonable simulation times. To address this need, this work presents a methodology to emulate the aforementioned QM phenomena within a commercial drift-diffusion simulator, Sentaurus Device (S-Device) \cite{SDev}, leveraging its C++ physical model interface (PMI).

The remainder of this paper is organized as follows. Section~\ref{sec:models} details the C++ PMI models developed to replicate SET behavior. The 5-gate double-QD FinFET device architecture used to validate our models is described in Section~\ref{sec:setup}. Section~\ref{sec:results} presents simulation results along with the post-processing methodology employed to evaluate the Rabi frequency. Finally, Section~\ref{sec:conclusions} concludes the paper.

\section{TCAD modeling of SET behavior}\label{sec:models}
A single-electron transistor consists of a conducting island of charge carriers (either electrons or holes) isolated from the source and drain reservoirs by electrostatic potential barriers, such as those formed beneath the thick spacers of a FinFET architecture. The island is capacitively coupled to a control gate, for instance via a metal-oxide-semiconductor (MOS) structure. While increasing the gate bias shifts the island potential, carriers from the reservoirs are initially prevented from entering the island. This restriction arises because adding a single hole to the island raises the electrostatic potential energy of the system, rendering the charging process thermodynamically unfavorable. This phenomenon is known as the Coulomb blockade. At specific gate voltages, however, the energy cost of adding or removing a carrier vanishes, meaning that the total potential energy remains invariant under a change in charge state. At these alignment conditions, the island charge changes discretely by a single hole, leading to a characteristic step-like charging profile. Once the Coulomb blockade is lifted, holes can transition freely between the reservoirs and the island. Consequently, under a small source-to-drain bias, sharp peaks in the drain current are observed at the gate voltages corresponding to charge transitions. Standard TCAD simulators rely on continuous grand-canonical and classical physics without accounting for discrete Gibbs statistics at the reservoir contacts. As such, they cannot inherently reproduce this single-carrier behavior. To overcome this limitation, we have implemented a novel approach through the physical model interface (PMI) of the S-Device package that effectively emulates SET characteristics within a drift-diffusion framework.

\subsection{Modeling step-like discrete charging}\label{subsec:effmass}
An example application, a two-QD 5-gate FinFET-like device structure, is shown in Fig.~\ref{fig:device3d} and described in Section~\ref{sec:setup}. When a negative voltage is applied to the plunger gate P1 ($V(\text{P1})$) and swept, the hole quasi-Fermi energy ($E_{\mathrm{F,p}}$) rises. To enforce discrete charging, we modulate the effective density-of-states (DOS) mass of holes ($m_{\mathrm{h}}$) such that the integrated hole population within the $i$-th QD region of volume $\Omega_i$, given by $\int_{\Omega_i} p(\vec{r}) d^3r$, is constrained to integer values, regardless of the continuous shift in $V(\text{P1})$. In other words, $m_{\mathrm{h}}$ becomes a function of $V(\text{P1})$. This feature is implemented via the DOS mass PMI within S-Device, which permits overwriting the default carrier masses with user-defined values. Specifically, the hole DOS mass is dynamically updated at the conclusion of each bias point calculation to ensure that the total hole count within the $i$-th QD volume exactly matches a discrete integer. The details of this adaptive mass adjustment algorithm are provided in Appendix~\ref{app:discretecharging}. Importantly, our implementation natively supports an arbitrary number of quantum dots, with individual regions specified by name. By doing so, the algorithm successfully reproduces the characteristic step-like charging behavior in the simulated device. The spatial domains where this discrete charging PMI is active are highlighted by the orange overlay in Fig.~\ref{fig:activereg}.

\subsection{Modeling current peaks}\label{subsec:mob}
In SET, the onset of a charging step typically coincides with a sharp peak in the device current. We account for this behavior by modulating the carrier mobility within the transition regions between the QDs and the source/drain reservoirs. To this end, a mobility multiplier framework is introduced as follows:
\begin{align}
\mu_h(T) &= k \cdot \mu_0 \cdot \left(\frac{T}{300\,\text{K}}\right)^{-2.2}  \label{eq:2} \\
k &= \begin{cases} 1.0 & \text{in the ON state} \\ 10^{-5} & \text{otherwise}. \end{cases}
\end{align}
Here, $\mu_0$ represents the bulk hole mobility at 300~K, which accounts for acoustic and optical phonon scattering. The temperature-dependent mobility $\mu_h(T)$ is evaluated within the PMI via the so-called \verb-PMI_DopingDepMobility- routine, where explicit doping dependence is neglected for simplicity. The scaling factor $k$ is chosen to ensure a multi-order-of-magnitude increase in the peak current. It can be calibrated against experimental reference data.

The criterion defining the ``ON state'' varies between the regions connecting the QDs to the source/drain reservoirs and the regions separating adjacent QDs indicated by the blue overlay in Fig.~\ref{fig:activereg}. A comprehensive description of the mobility modulation algorithm is provided in Appendix~\ref{app:mobmodul}. Notably, the inter-dot transport model ensures that current flows only when the electrochemical potentials and thus the active energy levels of the two QDs align. Qubit manipulation is subsequently performed by de-tuning the voltage $V(\text{P2})$ applied to the P2 plunger gate. This operation decouples the quantized hole states of the two dots. Subsequently, microwave pulses are supplied to the P2 gate. This mobility modulation scheme guarantees that off-state leakage remains negligible during the qubit manipulation phase.

\subsubsection{Off-state leakage}
The two-qubit device is designed to operate at an ultra-low temperature of 1~K. However, because standard mobility models are typically uncalibrated in this cryogenic regime, conventional device simulations tend to overestimate the off-state leakage current. To address this issue, the constant mobility component $\mu_c$ in Eq.~(\ref{eq:2}) is scaled down by three orders of magnitude, effectively reducing the baseline hole mobility. This phenomenological adjustment, together with the aforementioned mobility modulation scheme, brings the simulated off-state currents into close agreement with experimental measurements. Although semi-empirical, this model successfully captures the current spikes observed during gate-voltage sweeps. It is worth noting that while theoretical models predict a gradual suppression of Coulomb blockade at temperatures exceeding a few Kelvin, this explicit temperature dependence is omitted in the present implementation.

\section{Simulation setup}\label{sec:setup}
\subsection{Device structure}
\Figure[t!](topskip=0pt, botskip=0pt, midskip=0pt)[width=0.35\textwidth]{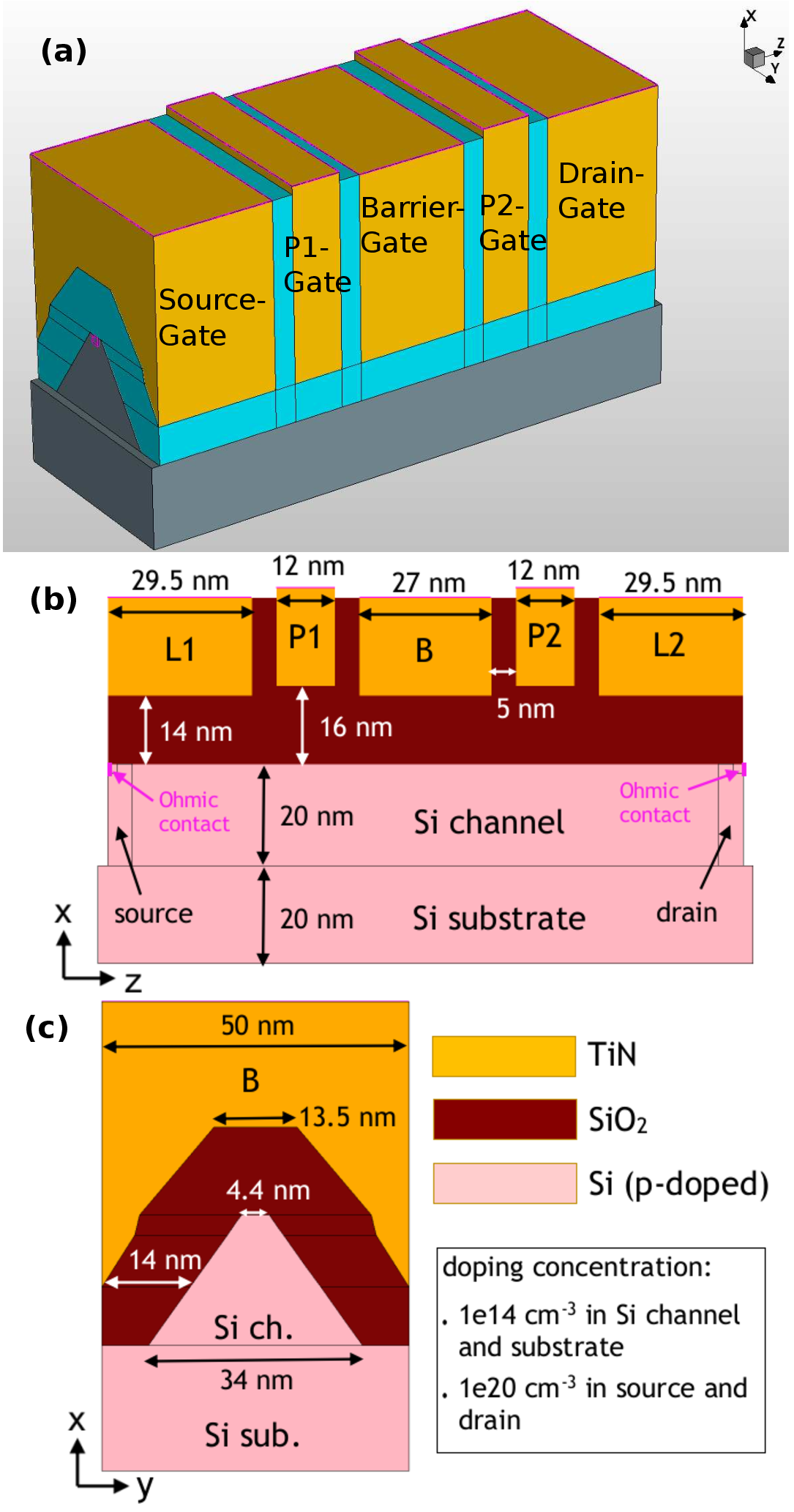}
{(a) Structure of the simulated 5-gate Si FinFET. Five gate contacts are used to modulate the electrostatic potential: two to electrostatically dope the source and drain extensions, two plunger gates to define the QDs, and one to modulate the barrier between both QDs. (b)/(c) Side/cross section view along/vertical to the fin direction. A MW signal (5 GHz, 12 mV amplitude) for spin qubit control is applied to gate P1. ((b)/(c) taken from \cite{ding}). 
\label{fig:device3d} }

\Figure[t!](topskip=0pt, botskip=0pt, midskip=0pt)[width=0.4\textwidth]{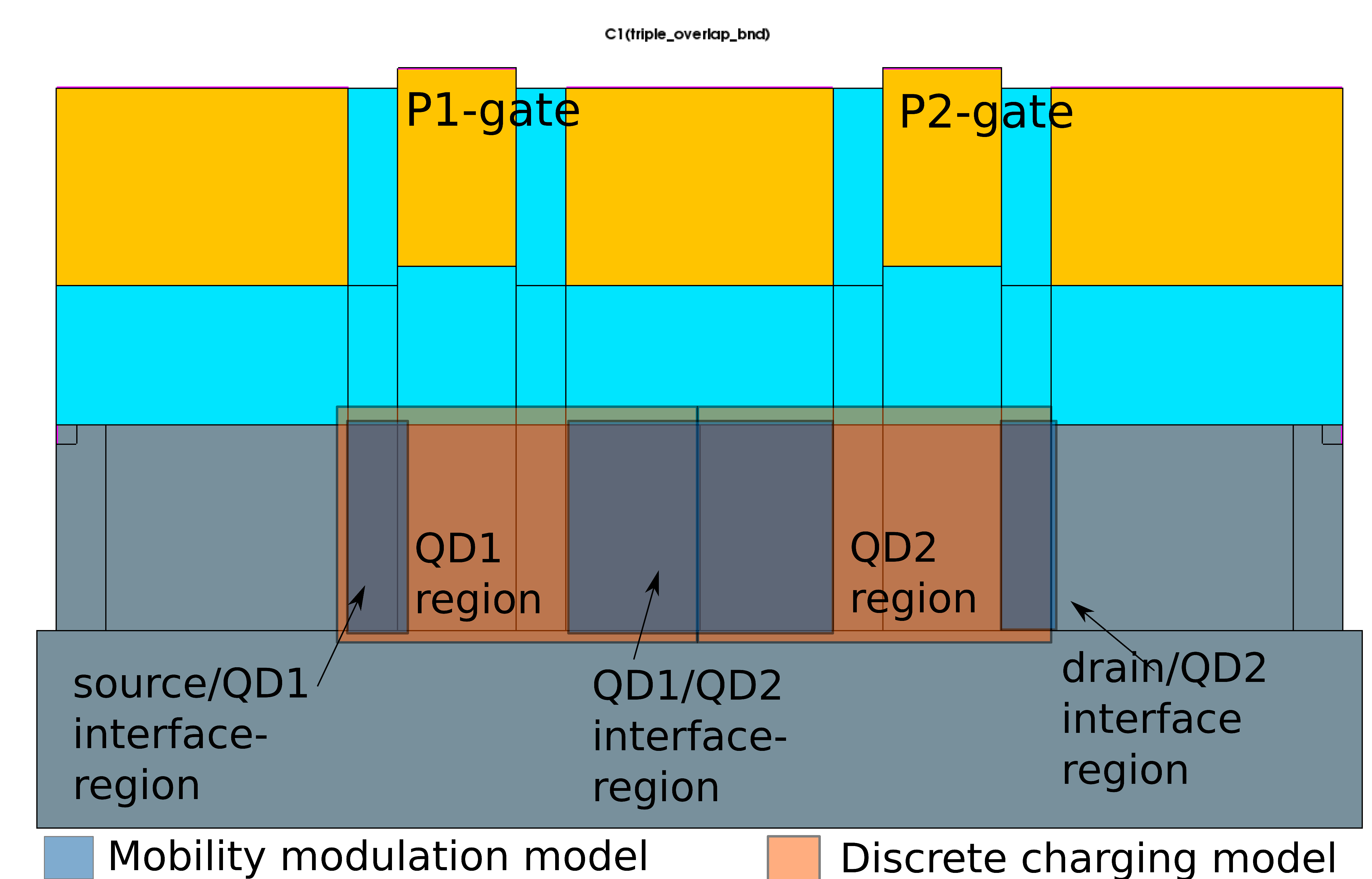}
{Cross-section of the device structure along the transport direction. Regions where mobility modulation is active are shown with blue overlay while those where discrete charging PMI models are active are highlighted with orange overlay. The two orange squares under the P1-gate and the P2-gate span the regions with the two QDs. Hole density is integrated in each of the squares to get the number of holes in each QD.
\label{fig:activereg} }

To validate the PMI models developed in Section~\ref{sec:models}, we simulate the three-dimensional, 5-gate FinFET architecture illustrated in Fig.~\ref{fig:device3d}(a). The device geometry and dimensions closely mimic the experimental double-QD device reported in Ref.~\cite{nat}. A vertical cross-section along the transport direction is depicted in Fig.~\ref{fig:device3d}(b). The architecture incorporates two lead gates, $L_1$ and $L_2$, which electrically induce high hole concentrations in the source and drain extensions, respectively. The plunger gates, $P_1$ and $P_2$, are positioned directly above the silicon channel areas hosting the two quantum dots, enabling control over their respective charge states via the applied gate biases. Furthermore, these gates serve to deliver the microwave (MW) electrical signals required for spin qubit manipulation. A central barrier gate, $B$, can be tuned to modulate the inter-dot tunnel coupling. The cross-sectional plane perpendicular to the transport direction is shown in Fig.~\ref{fig:device3d}(c), highlighting a triangular silicon fin that extends from source to drain. The gate oxide thickness beneath the plunge gates ($P_1, P_2$) is 16 nm, whereas that under the lead and barrier gates ($L_1, B, L_2$) is 14 nm. As illustrated, the two QDs are localized within the triangular section of the fin underneath gates $P_1$ and $P_2$, where they experience structural confinement from the oxide interface in the transverse plane and electrostatic confinement laterally via the potential differences established between the $L_1/B$ and $P_1$ gates, and the $L_2/B$ and $P_2$ gates.

\subsection{Simulation models}
Quantum confinement induced by the narrow silicon fin are incorporated via the density-gradient method, where a quantum correction potential $\Gamma_p$ is determined by solving an auxiliary equation \cite{wett01}. The directional pre-factors for $\Gamma_p$ are calibrated to ensure that the spatial charge distribution aligns closely with full 3D $k\cdot p$ Schr\"{o}dinger-Poisson reference calculations. Accordingly, the local hole density is evaluated using Fermi-Dirac statistics
\begin{align}\label{eq:holedens}
p(\vec{r}) &= N_{v} F_{1/2}\left(\frac{E_{v}+\Gamma_{p}-E_{f,p}}{k_{B}T}\right), \\
N_{v} &= \left(\frac{2\pi m_\mathrm{h} k_\mathrm{B}T}{\hbar^2}\right)^{3/2},
\end{align}
where $E_{f,p}$ denotes the hole quasi-Fermi level at position $\vec{r}$. Under standard drift-diffusion formulations, $E_{f,p}$ varies continuously with the applied gate voltage, yielding a quasi-linear charging of the QDs. In reality, however, carrier exchange between the discrete island and the source/drain reservoirs is governed by Gibbs statistics, which pins the electrochemical potential within the Coulomb blockade regimes. To mimic this discrete charging behavior, we dynamically adjust the hole DOS mass, as outlined in Subsection~\ref{subsec:effmass}. This modification effectively replicates the pinning of $E_{f,p}$ expected from Gibbs statistics, thereby capturing the electrostatic feedback of single-carrier charging on the SET. Concurrently, the characteristic current spikes in the transfer curves are reproduced by the mobility PMI framework, which modulates the carrier transport properties at the onset of each discrete charging step, as described in Subsection~\ref{subsec:mob}.

\section{Results and discussion}\label{sec:results}
\Figure[t!](topskip=0pt, botskip=0pt, midskip=0pt)[width=0.45\textwidth]{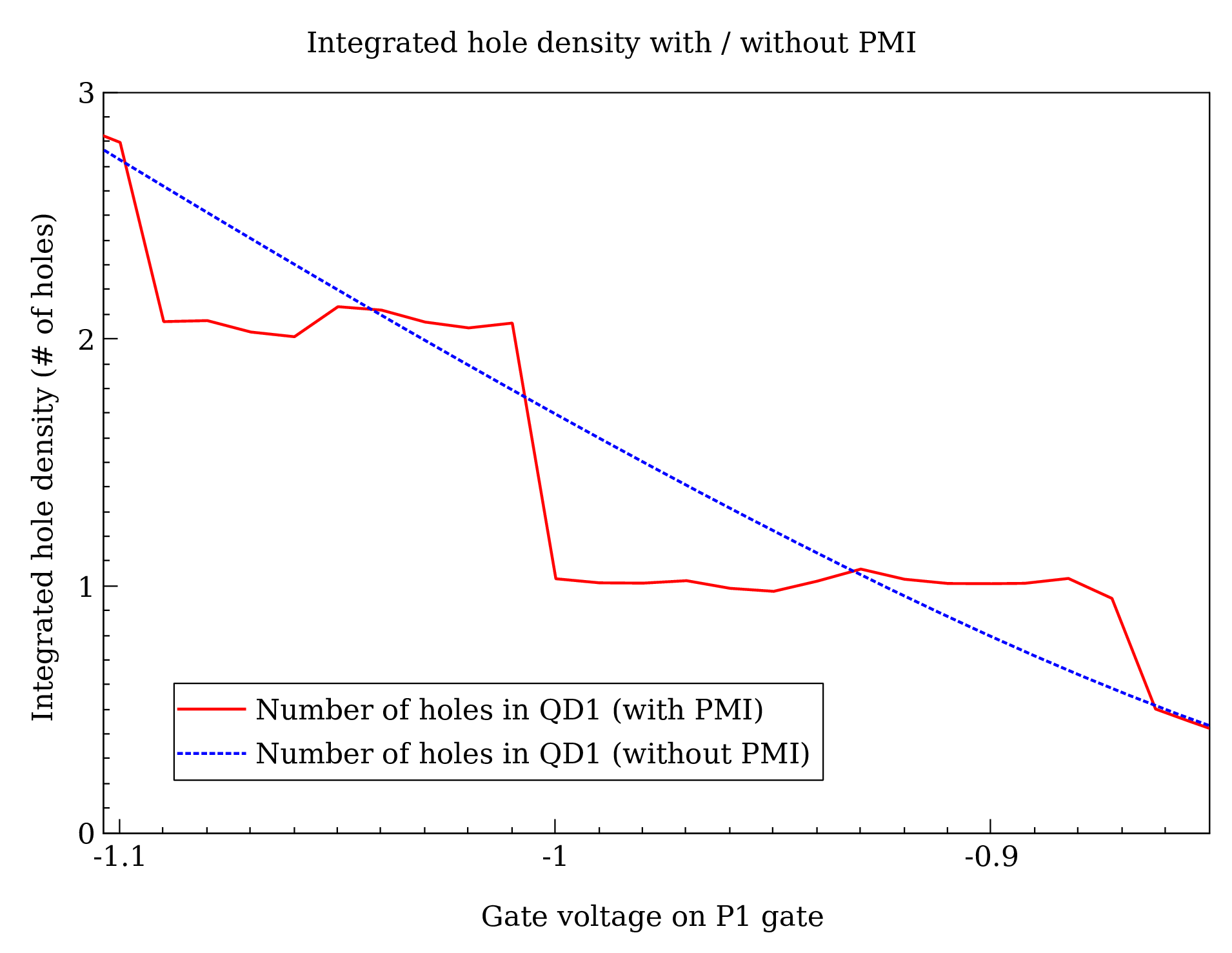}
{Integrated hole density in each of the QDs with (solid red line) and without (dashed blue line) the PMI models.
\label{fig:hdenspmi} }

\Figure[t!](topskip=0pt, botskip=0pt, midskip=0pt)[width=0.45\textwidth]{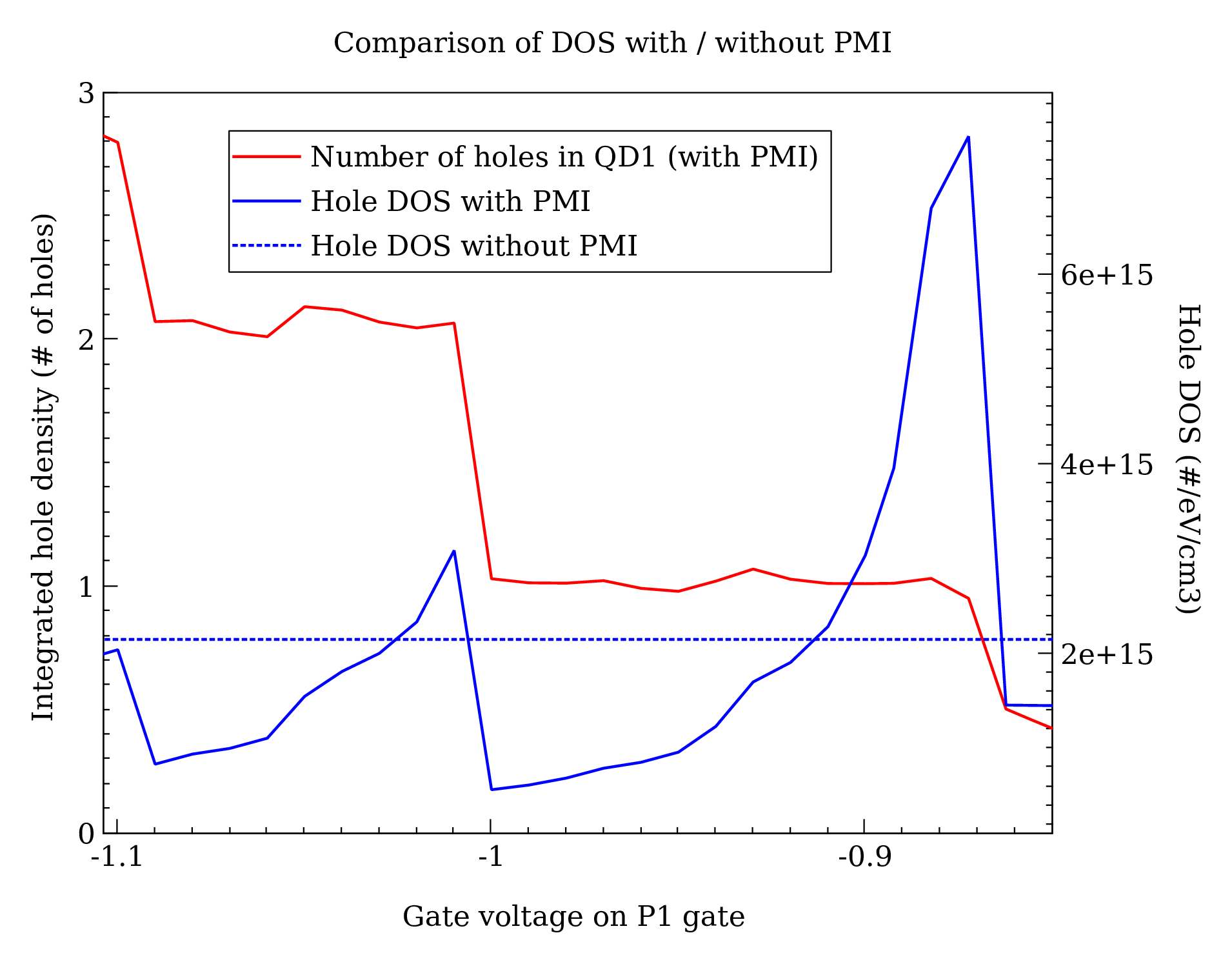}
{Hole DOS (N$_{v}$) in the QD region vs. gate voltage with (solid blue line) and without (dashed blue line) the PMI models. The number of holes is represented as well as the solid red line.
\label{fig:hdospmi} }

\subsection{DC characteristics}
\begin{figure}
\centering
\includegraphics[width=0.45\textwidth]{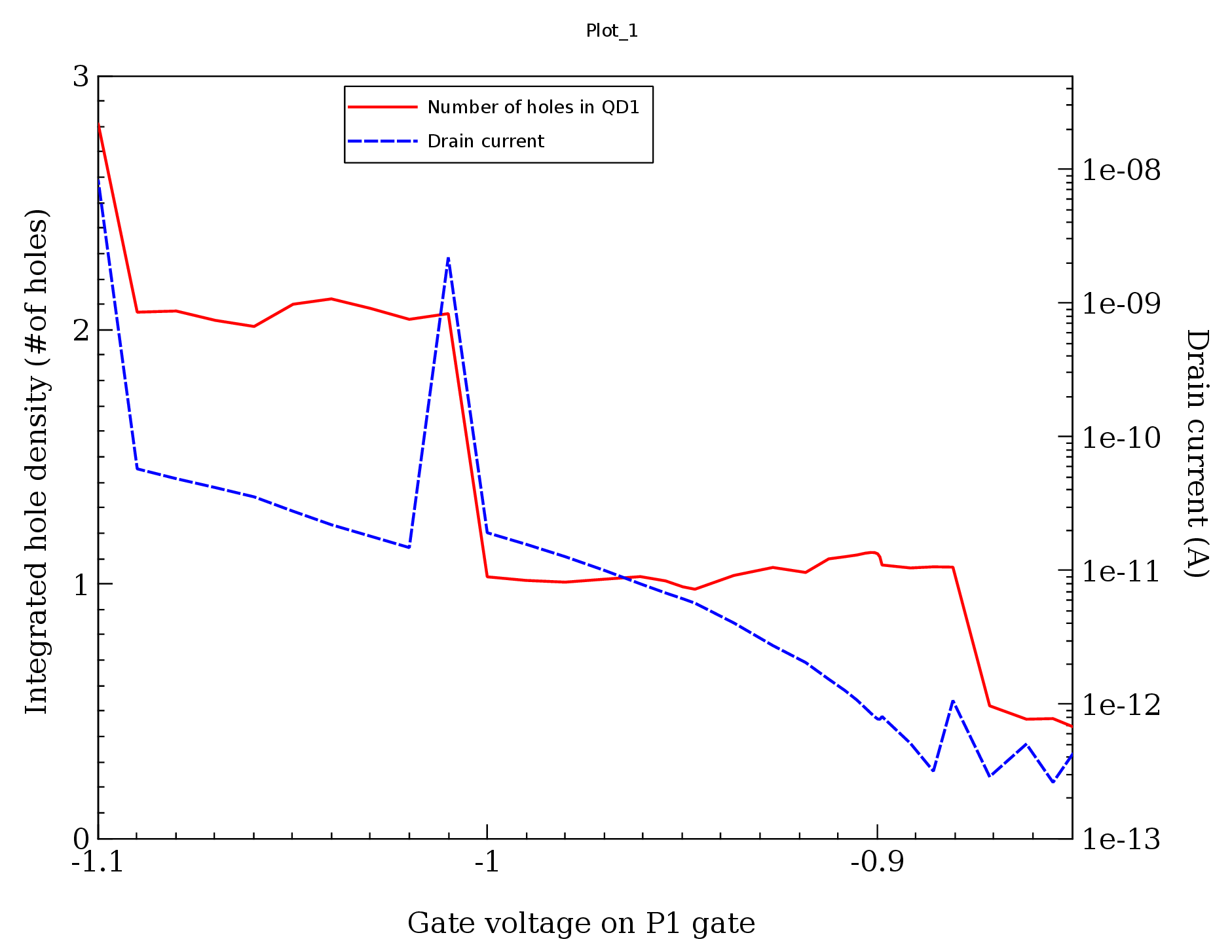}
\caption{Transfer characteristics (dashed blue line, right y-axis) and integrated hole density (solid red line, left y-axis) of the double QD FinFET device from before vs. gate voltage, using the PMI models developed in this paper. The current peaks appearing at the onset of the charging step are clearly visible.}
\label{fig:transferchar}
\end{figure}

The 5-gate double-QD FinFET structure from Fig.~\ref{fig:device3d} is simulated at a cryogenic temperature of 1~K using S-Device augmented with our custom PMI models. The total hole population within each quantum dot is obtained by integrating the local charge density at each bias step and is plotted as a function of the gate voltage in Fig.~\ref{fig:hdenspmi}. A comparison of the charging characteristics obtained with and without the adaptive DOS mass model (Subsection~\ref{subsec:effmass}) demonstrates that our approach successfully captures the distinct step-like charging profile. This discrete behavior is enforced by selectively tuning the valence band DOS solely within the defined QD regions, as illustrated in Fig.~\ref{fig:hdospmi}. Furthermore, the transfer characteristics of the device are evaluated using the mobility modulation scheme described in Subsection~\ref{subsec:mob} and are presented in Fig.~\ref{fig:transferchar}. Under a small source-drain bias of $V_{DS} = 1$~mV, sharp current spikes emerge precisely at the onset of each discrete charging step. These results confirm that the proposed mobility modulation model accurately reproduces the transport signatures of a single-electron transistor.

\subsection{AC response and Rabi frequency calculation}

Building upon the generalized TCAD framework for silicon FinFET spin qubit devices introduced in Ref.~\cite{ding}, we examine the influence of the discrete charging and mobility models on the AC performance of the quantum dots. This assessment is carried out by comparing the microwave-induced AC driving fields obtained with and without the PMI models active. Following the quasi-stationary simulation of the FinFET, small-signal AC simulations are executed at a representative bias point of $V(\text{P1}) = -0.92$~V. The simulator extracts the normalized imaginary component of the AC displacement current density ($\vec{J}^{\text{norm}}_D$). For a microwave signal with an amplitude of $V^{\text{ac}} = 12$ mV applied to the P1 gate\cite{pricomm}, the total AC displacement current density $\vec{J}^{\text{ac}}_D$ is given by:
\begin{equation}
\vec{J}^{\text{ac}}_D(\omega) = \vec{J}^{\text{norm}}_D(\omega) \cdot V^{\text{ac}}.
\end{equation}
\Figure[t!](topskip=0pt, botskip=0pt, midskip=0pt)[width=0.3\textwidth]{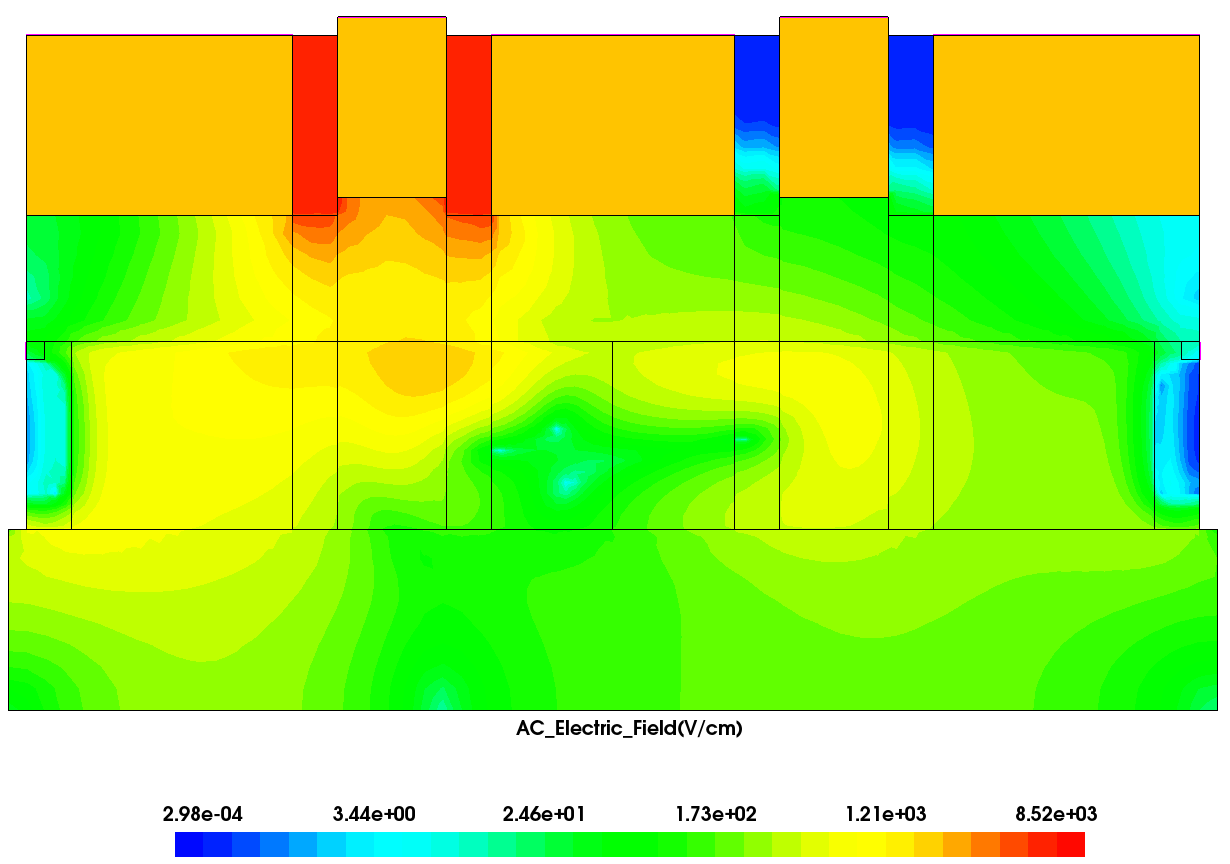}
{Spatial distribution of AC electric field generated by the MW signal (V$_\mathrm{ac} = 12\,$mV). \label{fig:acfield} }

\Figure[t!](topskip=0pt, botskip=0pt, midskip=0pt)[width=0.3\textwidth]{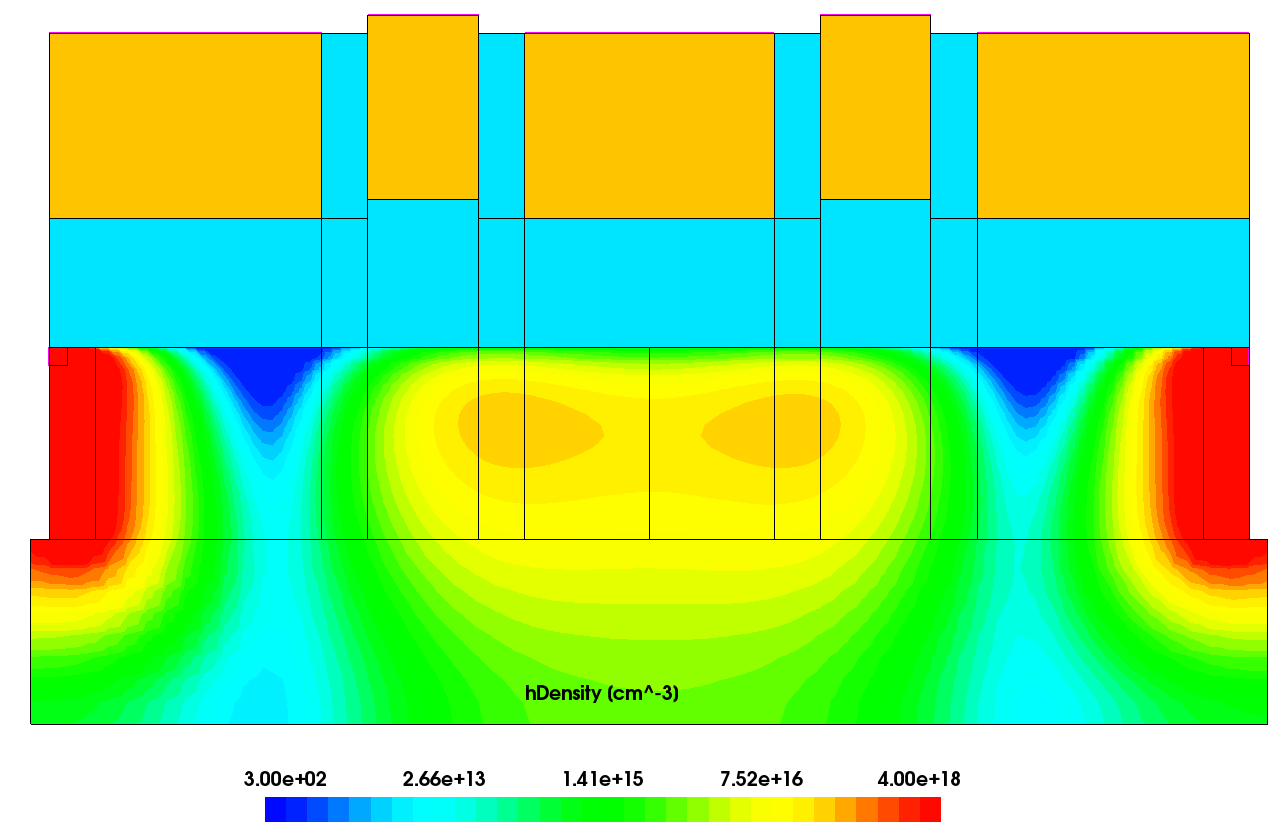}
{Hole density obtained at V(P1) = -0.92\,V. Peak hole density is located away from the oxide interface, where AC electric field is weak. This lowers Rabi frequency. \label{fig:acdensity} }

Because the induced AC electric field is proportional to the displacement current, the effective field polarization vector for each QD is computed by taking the spatial average of the local AC vector field, weighted by the stationary DC hole density profile:
\begin{align}
\vec{J}^{\text{ac}}_D &= -i \omega \epsilon \nabla \phi^{\text{ac}}, \nonumber \\
\mathcal{R}(\vec{F}^{\text{ac}}) &= \mathcal{I}(\vec{J}^{\text{ac}}_D) / (\omega \epsilon), \label{eq:acfield} \\
\vec{F}^{\text{ac}}_{\text{avg},i} &= \frac{1}{\int_{\Omega_i} p(\vec{r}) d^3r} \int_{\Omega_i} \mathcal{R}(\vec{F}^{\text{ac}}(\vec{r})) \cdot p(\vec{r}) d^3r. \label{eq:avgfield}
\end{align}

The resulting spatial distributions of the AC electric field and the DC hole density at $V(\text{P1}) = -0.92$~V are displayed in Figs.~\ref{fig:acfield} and \ref{fig:acdensity}, respectively. The peak of the hole density distribution is located away from the oxide interface, where the AC driving field is relatively weak, which reduces the magnitude of $\vec{F}^{\text{ac}}_{\text{avg}}$ and consequently lowers the Rabi frequency. Enhancing the electrostatic coupling between the plunge gates and the QDs would conversely increase this field intensity and accelerate the driving speed. The calculated components of the average AC electric field vector are summarized in Table~\ref{tab:avgfield}.

\begin{table}[t]
\centering
\begin{tabular}{|c || c | c | c | c |}
\hline
     & $F^{ac}_x$  & $F^{ac}_z$ & $\Phi$ & $f_\mathrm{Rabi}$ (MHz) \\[1mm]
\hline
  QD1 (PMI)  & -227 & 341 & 56.35\textdegree & 59.84 \\[1mm]
  QD1 (no PMI) & -235 & 319 & 53.67\textdegree & 60.76 \\[1mm]
\hline
  QD2 (PMI)  & 54.6 & 13.63 & 14.13\textdegree & 7.53 \\[1mm]
  QD2 (no PMI) & 43.92 & 6.79 & 8.79\textdegree & 7.11 \\[1mm] 
\hline
\end{tabular}
\caption{Components of field polarization (in V/cm) vector corresponding to each of the QDs (1/1 hole case) calculated by weighted average of AC response. Electric field along y-axis ($F^{ac}_y$) is zero. }\label{tab:avgfield}
\end{table}

The AC electric field generated by the microwave pulse drives electric dipole spin resonance (EDSR) within the quantum dot. The coupled effect of the spin-orbit interaction and the oscillating electric field can be expressed via the driving vector:
\begin{align}
\vec{\Omega}(t) &= \vec{\Omega}_0 \cdot \sin(\omega_{\text{ac}} t), \\
\vec{\Omega}_0 &= \frac{-q\vec{F}^{\text{ac}}_{\text{avg}}}{m_{\text{h}} E_0^2} \cdot \left( \lambda_{\text{so}}^{-1}\sin(\Phi)\hat{x} + \lambda_{\text{so}}^{-1}\cos(\Phi)\hat{z} \right), \label{eq:omega0}
\end{align}
where $E_0$ represents the spatial confinement energy of the dot and $\lambda_{\text{so}} = 30.26$nm is the characteristic spin-orbit length \cite{golovach06,bosco21} in a Si triangular nanowire of 34nm side-length. $\Phi$ denotes the angle of the AC electric field vector relative to the $x$-axis. Due to structural symmetry, the $y$-component of $\vec{\Omega}_0$ vanishes. The effective time-dependent magnetic field experienced by the holes is then given by:
\begin{equation}
\vec{B}_{\text{eff}} = 2 \vec{B}_{\text{static}} \times \vec{\Omega}_0,
\end{equation}
where $\vec{B}_{\text{static}} = 123\,\hat{y}$~mT is the externally applied static magnetic field. This interaction directly dictates the Rabi oscillation frequency according to:
\begin{equation}\label{eq:rabi}
f_{\text{Rabi}} = \frac{g \mu_{\text{B}} |\vec{B}_{\text{eff}}|}{2\pi \hbar},
\end{equation}
where the Land\'{e} $g$-factors are extracted from experimental data \cite{nat} and set to 1.94 for QD1 and 2.35 for QD2.

The effective Bohr radius $a_{\text{eff}}$ of the QD state is evaluated from the hole density distributions obtained via the quantum-corrected TCAD simulations. Specifically, tracking the product of the charge density and a radial distance function relative to the dot center reveals distinct maxima along each of the six Cartesian directions, defining the directional Bohr radii. The pronounced structural anisotropy of the fin results in highly anisotropic confinement dimensions. For the evaluation of the confinement energy, a geometric mean of $3.36$~nm is utilized, yielding an effective confinement energy $E_0 = \hbar^2 / (2 m_{\text{h}} a_{\text{eff}}^2) = 6.9$~meV.

Using Eq.~\ref{eq:rabi}, the Rabi frequency of QD1 is evaluated to be 60~MHz, which is in good agreement with the experimentally reported range of 30 to 40~MHz \cite{nat}. Table~\ref{tab:avgfield} details the calculated field amplitudes, vector orientations, and resulting Rabi frequencies for both QDs under the different simulation configurations. Notably, the inclusion of the PMI framework does not significantly alter the evaluated Rabi frequencies, confirming that the emulation models capture transport and charging signatures without introducing unphysical artifacts into the underlying AC field distributions.

\section{Conclusions}\label{sec:conclusions}
In summary, we have developed a suite of TCAD models designed to capture the discrete, step-like charging of quantum dots and the associated current transport signatures in silicon FinFET spin qubit devices. These models have been successfully integrated into a classical drift-diffusion solver via a C++ physical model interface (PMI). Our simulation results demonstrate that this framework effectively emulates single-electron transistor behavior, accurately reproducing both the Coulomb blockade charging steps and the corresponding current spikes at the charge transition thresholds. Crucially, validation tests confirm that the introduction of these emulation models does not introduce unphysical perturbations into other simulated quantities. Consequently, this approach significantly extends the capabilities of conventional TCAD tools, allowing for the efficient investigation of multi-qubit architectures without the prohibitive computational overhead of full quantum transport solvers.

Furthermore, we have introduced a comprehensive post-processing methodology to evaluate the Rabi driving frequency directly from the microwave-induced AC electric field distributions. The close agreement between our calculated frequencies and available experimental data firmly validates the predictive capability of this modeling pipeline.

\appendix
\section{Step-like discrete charging algorithm}\label{app:discretecharging}

\Figure[t!](topskip=0pt, botskip=0pt, midskip=0pt)[width=0.49\textwidth]{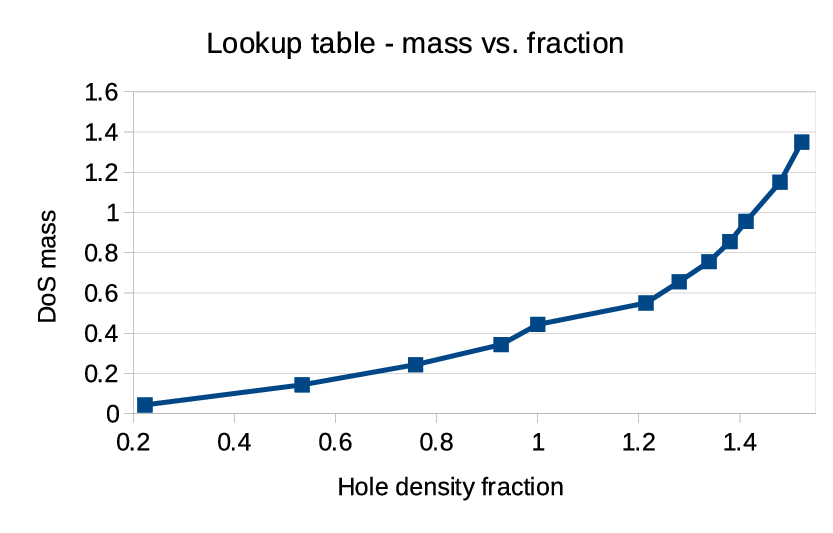}
{Lookup table to determine DOS mass for the desired scaling of the hole density. \label{fig:massvsfrac} }

This appendix describes the numerical algorithm implemented to emulate the discrete, step-like charging of quantum dots within a drift-diffusion framework. Leveraging the DOS mass PMI framework, the effective hole mass is dynamically adjusted at the end of each bias step to constrain the integrated hole population within the QD volume to an integer value. The explicit procedural steps are outlined below:
\begin{enumerate}
\item A preliminary convergence solution is obtained at a given bias point to evaluate the baseline charge distribution.
\item The local hole density is spatially integrated within each designated QD region ($\Omega_i$) to determine the continuous, fractional hole count. This integration is executed using the \verb-PMI_NewtonStep- routine according to:
\begin{equation}
p_i = \int_{\Omega_i} p(\vec{r}) d^3r = \sum_{v\in \Omega_i} p[v] \cdot A[v],
\end{equation}
where $i$ denotes the QD index, $v$ represents a mesh vertex within the domain $\Omega_i$, and $A[v]$ is the associated Voronoi volume. This monitoring step does not modify the standard convergence criteria of the solver.
\item The local maximum of the valence band (VB) energy within each QD region is identified and stored, utilizing the \verb-PMI_NewtonStep- interface.
\item Within the \verb-PMI_EffectiveMass- routine, the fractional hole population $p_i$ is retrieved for each target region to compute a scaling factor $f_i$:
\begin{equation}
f_i = \frac{\floor*{p_i + 0.5}}{p_i},
\end{equation}
where $\floor{\cdot}$ represents the floor operator. The offset of $0.5$ ensures that a charge transition is triggered precisely when the fractional charge crosses half-integer thresholds ($0.5, 1.5, 2.5, \dots$). Note that $f_i$ can be greater or less than unity.
\item The effective DOS mass $m_{\mathrm{h},i}$ inside the domain $\Omega_i$ is then updated to scale the local carrier density by the factor $f_i$. The required mass adjustment is determined via a pre-calculated lookup table mapping mass ratios to density scaling factors (shown in Fig.~\ref{fig:massvsfrac}). The update is applied if and only if $p_i \ge 0.5$, and the routine loop runs sequentially over all defined QDs.
\item Once the adjusted hole effective mass is established, the solver is instructed via \verb-PMI_NewtonStep- to re-solve the current bias point using the updated mass parameters. This two-step iterative sequence ensures that the discrete electrostatic feedback is self-consistently incorporated at each individual bias step, as schematically detailed in the flowchart of Fig.~\ref{fig:flowchart}.
\end{enumerate}

\Figure[t!](topskip=0pt, botskip=0pt, midskip=0pt)[width=0.35\textwidth]{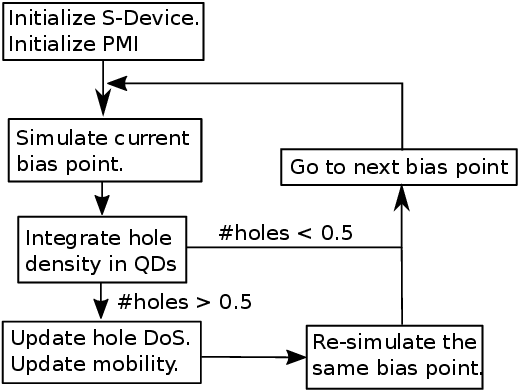}
{Flowchart showing the two-step simulation method used to update hole DoS. \label{fig:flowchart} }

\section{Mobility modulation algorithm}\label{app:mobmodul}
This section details the mobility modulation algorithms developed to reproduce the transport characteristics of a Single-Electron Transistor.

\subsubsection{Mobility Modulation at the Reservoir Contacts}
To replicate the current spikes that accompany charge transitions, the carrier mobility in the domains connecting the QDs to the source/drain reservoirs is regulated using the following protocol:
\begin{enumerate}
\item The self-consistent mass adjustment loop detailed in Appendix~\ref{app:discretecharging} is fully executed.
\item The integer hole count in the $i$-th QD is compared against its value from the previous bias step. If a charge transition has occurred, the mobility multiplier $k$ is set to its `ON-state' value ($1.0$). Conversely, if the charge state remains unchanged, the multiplier is set to the `Off-state' value ($10^{-5}$).
\item The reference hole count for the QD is updated to the current state for the next bias step.
\end{enumerate}
This ensures that a conductive path to the reservoirs is established exclusively during active charging transitions.

\subsubsection{Mobility Modulation Between Adjacent Quantum Dots}
Owing to three-dimensional quantum confinement, quantum dots exhibit discrete energy levels rather than a continuous density of states. Consequently, inter-dot current can flow only when the quantized energy levels of adjacent dots align energetically. In this model, we determine this alignment condition by evaluating whether the local maximum of the valence band (VB) energy in each QD region falls within a specified proximity tolerance. Since the adjacent quantum dots are structurally identical, their discrete energy levels maintain a fixed position relative to their respective VB maxima, making this energy tracking approach physically justified. The inter-dot mobility modulation is implemented as follows:
\begin{enumerate}
\item The self-consistent mass adjustment loop is completed up to Step 6.
\item The local VB maxima of the neighboring QDs are compared. If they are identical within a relative tolerance of 0.5\%, the mobility multiplier $k$ in the inter-dot region is set to the `ON-state' value; otherwise, it defaults to the `Off-state' value.
\end{enumerate}

\EOD
\end{document}